\documentclass[
    reprint,twocolumn,
    aps,prb,10pt,amsmath,amssymb,
    longbibliography,superscriptaddress,
    showpacs,preprintnumbers,
    nofootinbib,
]{revtex4-2}

\usepackage{xr-hyper}
\usepackage[colorlinks=true, linkcolor=blue, citecolor=blue, urlcolor=blue, filecolor=blue]{hyperref}
\usepackage{bm,bbm,bbold}
\usepackage{braket}
\usepackage{mathtools}
\usepackage{amsmath,amssymb,amsfonts}
\usepackage[dvipsnames]{xcolor}
\usepackage{graphicx}
\usepackage[section]{placeins}
\usepackage{multirow}
\usepackage{orcidlink}
\usepackage[normalem]{ulem}  
\usepackage{xspace}
\usepackage{dcolumn}
\usepackage[T1]{fontenc}
\usepackage{booktabs}
\usepackage{adjustbox}

\begin{document}

\title{Impact of thermal expansion and phonon anharmonicity on the phonon-limited mobility of CsSnI$_3$ from first principles}

\author{Ao Wang}
\email{ao.wang@uclouvain.be}
\affiliation{European Theoretical Spectroscopy Facility, Institute of Condensed Matter and Nanosciences, Universit\'e catholique de Louvain, Chemin des \'Etoiles 8, B-1348 Louvain-la-Neuve, Belgium.}%

\author{Olle Hellman}
\email{olle.hellman@tum.de}
\affiliation{Physics Department, TUM School of Natural Sciences, Technical University of Munich, 85748 Garching, Germany.}%

\author{Samuel Ponc\'e}
\email{samuel.ponce@uclouvain.be}
\affiliation{European Theoretical Spectroscopy Facility, Institute of Condensed Matter and Nanosciences, Universit\'e catholique de Louvain, Chemin des \'Etoiles 8, B-1348 Louvain-la-Neuve, Belgium.}%
\affiliation{WEL Research Institute, Avenue Pasteur 6, 1300 Wavre, Belgium.}%

\date{\today}

\begin{abstract}
Predicting carrier transport in halide perovskites requires accounting for both thermal expansion and strong lattice anharmonicity.
We investigate their combined effects on the phonon-limited mobility of cubic CsSnI$_3$ by evaluating the Helmholtz free energy and solving the iterative Boltzmann transport equation including both effects.
We introduce a global fit procedure of the effective force constants over volume and temperature to obtain the Helmholtz free-energy surface, from which the equilibrium volumes are determined.
We find that the temperature-dependent volumes calculated with the PBEsol functional are close to experiment, with a volumetric thermal expansion coefficient of 121~$\times$~$10^{-6}~\mathrm{K}^{-1}$ compared with the measured value of about 125~$\times$~$10^{-6}~\mathrm{K}^{-1}$.
Thermal expansion reduces both electron and hole mobilities through increased effective masses and enhanced phonon scattering.
Phonon anharmonicity removes the imaginary modes of the harmonic phonon dispersion and partially cancels this reduction.
With both thermal expansion and phonon anharmonicity included, the calculated phonon-limited electron and hole mobilities are about 230 and 582~cm$^{2}$V$^{-1}$s$^{-1}$ for CsSnI$_3$ at 400~K, respectively.
The hole scattering spectrum reveals that the dominant hole scattering channel is induced by optical phonons with energies near 16~meV.
\end{abstract}

\maketitle

\section{Introduction}

Halide perovskites have attracted tremendous interest for their potential application in solar cells~\cite{Jena2019}.
Since 2009, the power conversion efficiency of lead-based perovskite solar cells has increased from 3.8\%~\cite{Kojima2009} to more than 27\%~\cite{Xiong2025}, driven by experimental advances such as crystal-facet and lattice engineering, defect and grain engineering, and water-based fabrication~\cite{Jamesh2025}.
Compared with silicon solar cells, lead-based halide perovskites offer a tunable band gap~\cite{Eperon2014}, a low carrier recombination rate~\cite{Stranks2013}, and a low cost~\cite{Liu2025}.
However, the toxicity of lead is a barrier to large-scale applications, which has motivated many studies of lead-free perovskites~\cite{Zhang2025,Liu2018}.
Since the carrier mobility is of great importance for the performance of solar cells~\cite{Gu2019,Herz2017}, it is crucial to understand the carrier mobility in lead-free perovskites.

From a theoretical perspective, predicting the carrier mobility of halide perovskites is more challenging than for conventional semiconductors.
First, the soft lattice of halide perovskites gives rise to strong phonon anharmonicity, and harmonic density-functional perturbation theory (DFPT) calculations often yield imaginary phonon frequencies~\cite{Baroni1987,Giannozzi1991,Gonze1997}.
These imaginary modes prevent a direct evaluation of electron-phonon scattering and make even the intrinsic phonon-limited mobility difficult to determine.
Various methods have been developed to describe the finite-temperature lattice dynamics of strongly anharmonic materials, including the self-consistent phonon (SCP) method~\cite{Tadano2018}, the temperature-dependent effective potential (TDEP) method~\cite{Hellman2013}, the stochastic self-consistent harmonic approximation (SSCHA)~\cite{Errea2014}, and \textit{ab initio} molecular dynamics (aiMD)~\cite{Iftimie2005}.
Several pioneering studies have incorporated anharmonic phonons into electron-phonon and carrier-mobility calculations, leading to reasonable predictions for SrTiO$_3$~\cite{Zhou2018}, CsSnI$_3$~\cite{Zhang2022}, and CsSnBr$_3$~\cite{Yin2025}.

Second, thermal expansion provides another important source of temperature dependence.
Halide perovskites generally exhibit large thermal expansion because of their soft lattice and low bulk modulus, and CsSnI$_3$ has a particularly large volumetric thermal expansion coefficient, around 125~$\times$~$10^{-6}~\mathrm{K}^{-1}$~\cite{Chung2012,Monacelli2023,Mu2023}.
Thermal expansion changes the bond lengths, thereby modifying the band dispersion, carrier velocity, and effective mass, which can be efficiently evaluated using Wannier interpolation~\cite{Pizzi2020, Tsirkin2021}.
At the same time, the change in lattice parameter affects the phonon frequencies and the available scattering phase space, and therefore modifies the carrier lifetime.
Thermal expansion and explicit phonon anharmonicity thus affect the mobility through distinct but closely coupled mechanisms.
Although the quasiharmonic approximation (QHA) is commonly used to calculate thermal expansion, it is not directly applicable to cubic CsSnI$_3$ because its imaginary harmonic phonon frequencies make the vibrational free energy ill-defined~\cite{Ritz2019}.

An anharmonic free-energy approach is therefore required to determine the temperature-dependent equilibrium lattice parameter of cubic CsSnI$_3$.
We recently showed that thermal expansion and phonon anharmonicity should be considered together to correctly describe the electrical resistivity of metals~\cite{Wang2026}.
However, their combined effects on the carrier mobility of strongly anharmonic halide perovskites remain unexplored.

In this work, we investigate the effects of thermal expansion and phonon anharmonicity on the carrier mobility of CsSnI$_3$, a lead-free halide perovskite that contributed to both hole transport and light harvesting in an early all-solid-state solar cell~\cite{Kanatzidis2026}.
The study consists of two main parts.
First, the temperature-dependent lattice parameter is determined from free energies calculated over a volume-temperature ($V$-$T$) grid, with anharmonic effects included using the TDEP method~\cite{Knoop2024}.
To this end, we introduce a global fit procedure of the effective force constants over the complete $V$-$T$ grid.
We then perform a detailed analysis of the carrier mobility, examining the influence of the Heyd-Scuseria-Ernzerhof (HSE) hybrid functional and of spin-orbit coupling (SOC) on the electronic structure, the choice of semilocal exchange-correlation functional, thermal expansion, and phonon anharmonicity.

\section{Methods}

\subsection{Thermal expansion and phonon anharmonicity}

The Helmholtz free energy per atom is constructed as
\begin{equation}\label{eq:FH}
    F^{\mathrm{H}}(V,T) = U_0(V,T)+F^{\mathrm{ph}}(V,T),
\end{equation}
where $U_0$ is the baseline energy of the effective harmonic Hamiltonian and $F^{\mathrm{ph}}$ is the phonon free energy, both defined below.
This provides a continuous free-energy surface over the sampled volume-temperature range.
At each temperature, minimization of $F^{\mathrm{H}}$ with respect to volume gives the equilibrium volume $V^{\mathrm{eq}}(T)$, from which the thermal expansion coefficient follows directly.
The phonon contribution is expressed as~\cite{Hellman2013}
\begin{align}
    F^{\mathrm{ph}}(V,T) ={}& \frac{1}{N_{\mathbf{q}} N^{\mathrm{at}}} \sum_{\nu\mathbf{q}}\bigg[\frac{\hbar\omega_{\nu\mathbf{q}}(V,T)}{2} \nonumber \\
    & - k^{\mathrm{B}} T\ln\big(1+n_{\nu\mathbf{q}}(V,T)\big)\bigg], \label{eq:F_ph}
\end{align}
where $\mathbf{q}$ and $\nu$ are the phonon wavevector and branch index, $N_{\mathbf{q}}$ is the number of points in the full $\mathbf{q}$-point grid, and $N^{\mathrm{at}}$ is the number of atoms per unit cell.
$\omega_{\nu\mathbf{q}}(V,T)$ is the phonon frequency at volume $V$ and temperature $T$, and $n_{\nu\mathbf{q}}(V,T)$ is the corresponding Bose-Einstein occupation.
$k^{\mathrm{B}}$ is the Boltzmann constant and $\hbar$ is the reduced Planck constant.
To describe the reference energy $U_0$ over the $V$-$T$ surface, we separate it into a static contribution and a correction associated with the thermal distribution of atomic displacements,
\begin{equation}\label{eq:U0}
U_0(V,T)=E^{\mathrm{stat}}(V)+\Delta U_0(V,T),
\end{equation}
where $E^{\mathrm{stat}}(V)$ is the energy per atom of the undisplaced crystal, obtained by fitting the static DFT energies to an equation of state (EOS).
In the present work, the Vinet EOS~\cite{Vinet1987,Hebbache2004} is fitted to DFT total energies, with details given in Sec.~S1 of the Supporting Information (SI)~\cite{Wang2026-2} (see also Refs.~\cite{Benshalom2022,Shulumba2017,Vinet1987,Hebbache2004,thermoPW,Monkhorst1976,Pack1977} therein).
At each sampled state point $i$, the correction is calculated as
\begin{align}
\Delta U_0(V_i,T_i)={}&
\frac{1}{N^{\mathrm{sc}}}
\left\langle
V^{\mathrm{BO}}-
V^{\mathrm{TDEP}}(V_i,T_i)
\right\rangle_i \nonumber \\
&-E^{\mathrm{stat}}(V_i), \label{eq:DU0}
\end{align}
where $N^{\mathrm{sc}}$ is the number of atoms in the supercell.
$V^{\mathrm{BO}}$ is the Born-Oppenheimer potential energy of a displaced configuration obtained from DFT, and $V^{\mathrm{TDEP}}$ is the displacement-dependent part of the effective potential energy.
The average $\langle\cdots\rangle_i$ is taken over all configurations at state point $i$ generated by stochastic sampling~\cite{Shulumba2017}.
With configuration $s$ generated at state $i$, $V^{\mathrm{TDEP}}$ is expressed by
\begin{equation}\label{eq:VTDEP}
V_{i,s}^{\mathrm{TDEP}}=
\frac{1}{2}\sum_{\kappa\alpha\kappa'\beta}
\Phi_{\kappa\alpha\kappa'\beta}(V_i,T_i)
u_{\kappa\alpha is}u_{\kappa'\beta is},
\end{equation}
where $\Phi_{\kappa\alpha\kappa'\beta}$ denotes the second-order interatomic force constants (IFCs) between atoms $\kappa$ and $\kappa'$ along the Cartesian directions $\alpha$ and $\beta$.
$u_{\kappa\alpha is}$ is the displacement along the Cartesian direction $\alpha$ of atom $\kappa$ in configuration $s$.
To evaluate $\Delta U_0(V_i,T_i)$ continuously between the explicitly sampled state points, it is represented by a locally weighted quadratic polynomial fit, with details in Sec.~S1 of the SI~\cite{Wang2026-2}.

The phonon frequencies entering Eq.~\eqref{eq:F_ph} are obtained from temperature-dependent effective IFCs $\Phi_{\kappa\alpha\kappa'\beta}$, which include the effect of anharmonicity at finite temperature~\cite{Hellman2013,Knoop2024}.
In TDEP, these effective IFCs are obtained from a least-squares fit to the DFT forces acting on the atoms of thermally displaced supercell configurations.
In the stochastic TDEP (sTDEP) scheme used here~\cite{Shulumba2017,Knoop2024}, the configurations are generated by displacing the atoms according to the quantum canonical distribution of the effective harmonic Hamiltonian defined by the current IFCs; the forces are then computed with DFT, the IFCs are refitted, and the procedure is iterated until convergence.
The symmetry-constrained determination of the sTDEP IFCs at a single volume and temperature is described in detail in Benshalom \textit{et al.}~\cite{Benshalom2022}.
Here, we extend the same construction and introduce a global fit procedure to determine a single effective Hamiltonian that varies continuously in volume and temperature.
The central difference is that the irreducible IFCs are no longer treated as independent parameters at each $(V,T)$ point.
Instead, each irreducible IFC is assumed to be a smooth function of volume and temperature and is represented by a second-order polynomial in volume and temperature.
For a single state point $(V,T)$, the calculated forces for a configuration $s$ can be written in the usual symmetry-reduced form~\cite{Benshalom2022}
\begin{equation}\label{eq:fs}
    \mathbf{f}_s(V,T)=\mathbf{A}_s\mathbf{x}(V,T),
\end{equation}
where the vector $\mathbf{x}$ contains the $N^{\mathrm{irr}}$ irreducible IFCs and the matrix $\mathbf{A}_s$ contains the atomic displacements of configuration $s$ together with the symmetry relations that expand the irreducible parameters into the full force-constant tensors.
Equation~\eqref{eq:fs} is the linear system solved by least squares at a single state point, and $\mathbf{A}_s$ is the corresponding coefficient matrix.
In the present approach, every component $x_\mu$, with $\mu=1,\dots,N^{\mathrm{irr}}$, is written as
\begin{equation}\label{eq:poly}
    x_\mu(V,T)=
    \sum_{r,t} c_{\mu rt}\,
    \widetilde{V}^{r}\widetilde{T}^{t},
\end{equation}
where $\widetilde{V}$ and $\widetilde{T}$ are transformed volume and temperature coordinates, $r$ and $t$ are the integer exponents of the fitting polynomial in volume and temperature, and $c_{\mu rt}$ are the coefficients to be determined.
The definition of the transformed coordinates and of the exponents $(r,t)$ can be found in Sec.~S1 of the SI~\cite{Wang2026-2}.

For a configuration $s$ generated at the state point $(V_i,T_i)$, the force equation therefore becomes
\begin{equation}\label{eq:fis}
    \mathbf{f}_{i,s}(V_i,T_i)
    =\mathbf{A}_{i,s}\mathbf{x}(V_i,T_i)
    =\sum_{r,t}
    \widetilde{V}_i^{r}\widetilde{T}_i^{t}\,
    \mathbf{A}_{i,s}\mathbf{c}_{rt},
\end{equation}
where the vector $\mathbf{c}_{rt}$ collects the coefficients $c_{\mu rt}$ of all the irreducible IFCs.
Consequently, the equations from all configurations and all sampled volume-temperature points can be combined into one global least-squares problem for the full set of coefficients $\mathbf{c}=\{\mathbf{c}_{rt}\}$.
The forces from all configurations across the sampled $V$-$T$ grid are fitted simultaneously to determine the polynomial coefficients, while preserving the symmetry constraints of the fit at a single state point, Eq.~\eqref{eq:fs}.
During the self-consistent sTDEP procedure, the updated IFCs are used to generate new configurations at each state point, and the global fit includes configurations from both the current and previous iterations until convergence.
Details of the global IFC fit, as well as all the thermal expansion calculation details, are provided in Sec.~S1 of the SI~\cite{Wang2026-2}.

\subsection{Electron-phonon scattering}

The electron mobility $\mu_{\alpha\beta}^{\mathrm{e}}$ is obtained by solving the linearized Boltzmann transport equation (BTE)~\cite{Ponc2018,Ponce2020}:
\begin{equation}\label{eq:mu}
    \mu_{\alpha\beta}^{\mathrm{e}} = \frac{-1}{n^{\mathrm{c}}\Omega^{\mathrm{uc}}} \sum_{n \in \mathrm{CB}} \int \frac{\mathrm{d}^3\mathbf{k}}{\Omega^{\mathrm{BZ}}}\, v_{n\mathbf{k}\alpha}\, \partial_{E_\beta} f_{n\mathbf{k}},
\end{equation}
where CB denotes the conduction bands.
The hole mobility $\mu_{\alpha\beta}^{\mathrm{h}}$ has the same expression, except that the summation runs over the valence bands.
$n^{\mathrm{c}}$ is the carrier density, $\alpha$ and $\beta$ are Cartesian directions, $n$ and $\mathbf{k}$ are the band index and electron wavevector, $\Omega^{\mathrm{uc}}$ and $\Omega^{\mathrm{BZ}}$ are the volumes of the unit cell and of the first Brillouin zone, and $v_{n\mathbf{k}\alpha}$ is the electron band velocity.
The term $\partial_{E_\beta} f_{n\mathbf{k}}$ in Eq.~\eqref{eq:mu} is the linear variation of the electronic occupation in response to an external electric field $E_\beta$.
It is obtained by solving the iterative BTE (IBTE)~\cite{Ponce2020}
\begin{align}
\partial_{E_\beta} f_{n\mathbf{k}} ={}& e\frac{\partial f^0_{n\mathbf{k}}}{\partial\varepsilon_{n\mathbf{k}}} v_{n\mathbf{k}\beta}\tau_{n\mathbf{k}} \nonumber \\
&+ \frac{2\pi\tau_{n\mathbf{k}}}{\hbar}\sum_{m\nu}\int\frac{\mathrm{d}^3\mathbf{q}}{\Omega^{\mathrm{BZ}}} |g_{mn\nu}(\mathbf{k},\mathbf{q})|^2 \partial_{E_\beta} f_{m\mathbf{k}+\mathbf{q}} \nonumber \\
&\times\big[(n_{\nu\mathbf{q}}+1-f^0_{n\mathbf{k}})\delta(\varepsilon_{n\mathbf{k}}-\varepsilon_{m\mathbf{k}+\mathbf{q}}+\hbar\omega_{\nu\mathbf{q}}) \nonumber \\
&+(n_{\nu\mathbf{q}}+f^0_{n\mathbf{k}})\delta(\varepsilon_{n\mathbf{k}}-\varepsilon_{m\mathbf{k}+\mathbf{q}}-\hbar\omega_{\nu\mathbf{q}})\big], \label{eq:IBTE}
\end{align}
where the scattering rate is
\begin{align}
\frac{1}{\tau_{n\mathbf{k}}} ={}& \frac{2\pi}{\hbar}\sum_{m\nu}\int\frac{\mathrm{d}^3\mathbf{q}}{\Omega^{\mathrm{BZ}}}|g_{mn\nu}(\mathbf{k},\mathbf{q})|^2 \nonumber \\
&\times\big[(n_{\nu\mathbf{q}}+1-f^0_{m\mathbf{k}+\mathbf{q}})\delta(\varepsilon_{n\mathbf{k}}-\varepsilon_{m\mathbf{k}+\mathbf{q}}-\hbar\omega_{\nu\mathbf{q}}) \nonumber \\
&+(n_{\nu\mathbf{q}}+f^0_{m\mathbf{k}+\mathbf{q}})\delta(\varepsilon_{n\mathbf{k}}-\varepsilon_{m\mathbf{k}+\mathbf{q}}+\hbar\omega_{\nu\mathbf{q}})\big]. \label{eq:tau}
\end{align}
In Eqs.~\eqref{eq:IBTE} and~\eqref{eq:tau}, $e$ is the elementary charge, $\varepsilon_{n\mathbf{k}}$ are the electron eigenenergies, $f^0_{n\mathbf{k}}$ is the equilibrium Fermi-Dirac distribution, and $g_{mn\nu}(\mathbf{k},\mathbf{q})$ are the electron-phonon matrix elements for the scattering from state $n\mathbf{k}$ to state $m\mathbf{k}+\mathbf{q}$ by a phonon $\nu\mathbf{q}$~\cite{Ponce2020}.
We neglect the electronic transitions induced by phonons with $\omega_{\nu\mathbf{q}} < 0.1$~cm$^{-1}$.

\subsection{Computational details}

All first-principles calculations are performed with the \textsc{Quantum ESPRESSO} package~\cite{Giannozzi2017,Giannozzi2020}, using fully relativistic optimized norm-conserving Vanderbilt (ONCV) pseudopotentials~\cite{Hamann2013} from \textsc{PseudoDojo}~\cite{vanSetten2018}, generated with the Perdew-Burke-Ernzerhof (PBE)~\cite{Perdew1996} functional and its revised version for solids (PBEsol)~\cite{Perdew2008}.
The electronic structure is computed either without SOC or with SOC and the HSE06 screened hybrid functional~\cite{Heyd2003,Krukau2006} (SOC+HSE).
The mobilities are computed in both cases for PBE, and only with SOC+HSE for PBEsol.
For the SOC+HSE calculations, we use HSE06+SOC electronic
eigenvalues and wavefunctions, while the perturbing potentials
are obtained from PBE or PBEsol DFPT without SOC.
We use a plane-wave kinetic-energy cutoff of 80~Ry and a 12~$\times$~12~$\times$~12 Monkhorst-Pack $\mathbf{k}$-point grid~\cite{Monkhorst1976,Pack1977}.
The harmonic phonons, without anharmonic effects, are calculated with DFPT~\cite{Baroni2001,Gonze1997}, using an 8~$\times$~8~$\times$~8 $\mathbf{q}$-point grid and a threshold of 10$^{-16}$~Ry for the self-consistent Sternheimer equation.
The dielectric constant and Born effective charges, computed at $\mathbf{q}=\Gamma$, require denser 24~$\times$~24~$\times$~24 and 60~$\times$~60~$\times$~60 Monkhorst-Pack $\mathbf{k}$-point grids~\cite{Monkhorst1976,Pack1977} for PBE and PBEsol, respectively, to be converged, as shown in Sec.~S2 of the SI~\cite{Wang2026-2}.

The sTDEP calculations~\cite{Knoop2024,Shulumba2017} use $4\times4\times4$ supercells containing 320 atoms.
Atomic configurations are sampled from the quantum canonical ensemble of the effective harmonic Hamiltonian, and their forces are evaluated using fixed-geometry DFT calculations with $\Gamma$-point sampling, plane-wave cutoffs of 80 and 60~Ry and electronic self-consistency thresholds of $10^{-11}$ and $10^{-9}$~Ry for PBE and PBEsol, respectively.
Five to seven iterations are performed as detailed in Sec.~S2 of the SI~\cite{Wang2026-2}.
The DFPT dielectric tensors and Born effective charges are used for the nonanalytic correction to the dynamical matrices in sTDEP.
Dynamical quadrupoles vanish in cubic CsSnI$_3$ because all atomic sites possess inversion symmetry~\cite{Jhalani2020,Yin2025}.

To define the volume grid sampled in the sTDEP calculations with PBE, we use the experimental volumes at 300, 400, 500, 600, and 650~K~\cite{Chung2012}, expressed per formula unit as $V^{\mathrm{exp}}(T)$.
At 300 and 400~K, the experimental volumes of the non-cubic cells are divided by the number of formula units to obtain
equivalent pseudocubic volumes.
Independently, five volumes are obtained from static DFT calculations at 0~K under different pressures.
This 0~K DFT volume grid is assumed to represent the volume range at 300~K and is therefore used directly for the 300~K calculations.
For each higher temperature, the entire DFT volume grid is rescaled according to the relative thermal expansion observed experimentally, $V_i(T)=V_i^{\mathrm{DFT}}V^{\mathrm{exp}}(T)/V^{\mathrm{exp}}(300~\mathrm{K})$, where $V_i^{\mathrm{DFT}}$ denotes the $i$-th volume of the 0~K DFT grid.
This procedure produces five volumes at each of the five temperatures.
For PBEsol, the volume grid is rescaled as $V_i(T)=V_i^{\mathrm{DFT}}V^{\mathrm{exp}}(T)/V_0^{\mathrm{DFT}}$ at 400, 500, 600, and 650~K, where $V_0^{\mathrm{DFT}}$ is the zero-pressure DFT-relaxed volume at 0~K.
We exclude the 300~K result in PBEsol due to an excessively small band gap.
For the thermal-expansion calculations, the initial iteration uses one and four stochastically sampled configurations per $(V,T)$ point for PBE and PBEsol, respectively, with quantum statistics.
The number of newly generated configurations per grid point is doubled at each subsequent iteration, and the IFC fit uses all the current and previous configurations at each grid point.
For both functionals, the second-order IFCs are described by $N^{\mathrm{irr}}=102$ symmetry-independent parameters.
The volume- and temperature-dependent IFCs are represented by second-order polynomials, with six coefficients per irreducible IFC.
More computational details can be found in Sec.~S1 of the SI~\cite{Wang2026-2}.
Once the temperature-dependent lattice parameter is determined, separate sTDEP calculations are performed to converge the phonons at each equilibrium volume and temperature, with the configuration counts and iteration numbers given in Sec.~S2 of the SI~\cite{Wang2026-2}.

The electronic band structures are Wannier-interpolated with \textsc{Wannier90}~\cite{Pizzi2020}.
The Wannier representation was constructed using 12 Wannier functions in both electronic-structure treatments.
Without SOC, the initial projections comprised Sn $p$ orbitals and all three $p$ orbitals on each I atom.
For the SOC+HSE calculations, 12 spinor Wannier functions were initialized from Sn $p$ orbitals and one $p_x$ orbital on each I atom, including both spin projections. 
The disentanglement and frozen windows can be found in Sec.~S2 of the SI~\cite{Wang2026-2}.
For the mobility calculations, with IFCs from either DFPT or sTDEP, \textsc{Wannier90}~\cite{Pizzi2020} and \textsc{EPW}~\cite{Giustino2007,Ponce2016,Lee2023} are employed to solve the IBTE.
The 8~$\times$~8~$\times$~8 coarse $\mathbf{k}$- and $\mathbf{q}$-point grids are both interpolated onto 80~$\times$~80~$\times$~80 and 100~$\times$~100~$\times$~100 fine grids for the hole and electron mobilities with PBE, respectively, and onto 80~$\times$~80~$\times$~80 fine grids for both carriers with PBEsol, which ensures convergence (Sec.~S2 of the SI~\cite{Wang2026-2}).
A fixed Gaussian smearing of 25~meV is used for the Brillouin zone integration.
Importantly, the perturbed potential for the mobility calculation is computed within the harmonic approximation, as in Ref.~\cite{Yin2025}.

\section{Results and discussion}

\begin{figure*}[t]
    \centering
    \includegraphics[width=1.0\linewidth]{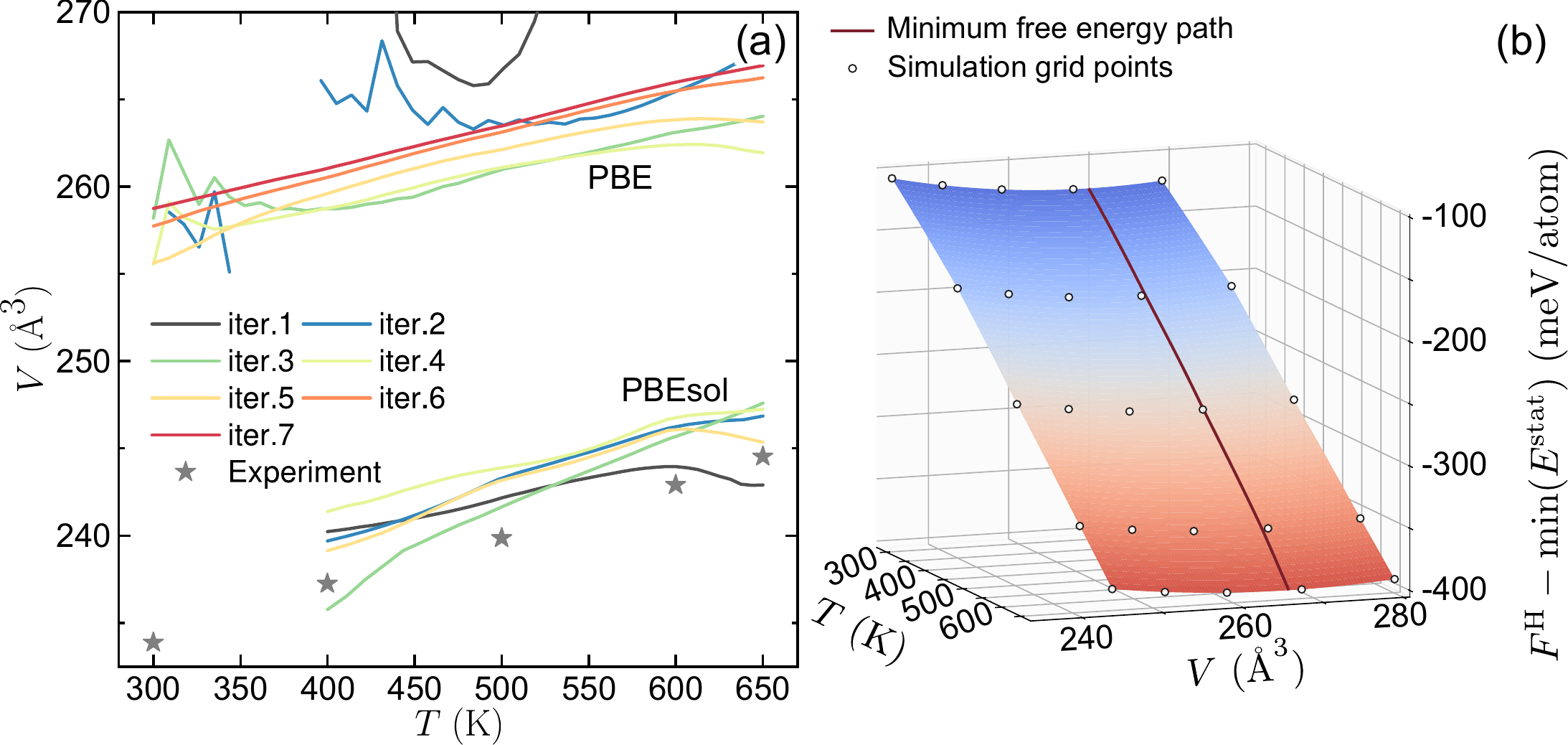}
    \caption{(a) Temperature-dependent volume of CsSnI$_3$ for successive sTDEP iterations with the PBE and PBEsol functionals, compared with experiment~\cite{Chung2012}.
    The experimental data at 300 and 400~K refer to noncubic phases and are expressed as equivalent pseudocubic volumes.
    (b) Helmholtz free-energy surface as a function of volume and temperature in CsSnI$_3$, obtained with the PBE functional at the seventh iteration.
    The data within the sampled grid are calculated by interpolating the IFCs.
    }
    \label{fig:fig1}
\end{figure*}

Thermal expansion is first calculated with sTDEP.
The static energy term in the free energy is described by a Vinet fit to the 0~K DFT data for both PBE and PBEsol, as shown in Sec.~S1 of the SI~\cite{Wang2026-2}.
The temperature-dependent volumes calculated with PBE and PBEsol are shown in Fig.~\ref{fig:fig1}(a).
For clarity, points with extremely large or small values in the first two PBE iterations are omitted from the figure.
After about five iterations, the temperature-dependent volume is converged.
Compared with experiment~\cite{Chung2012}, PBE systematically overestimates the absolute volume, whereas PBEsol gives smaller volumes that are closer to experiment.
The absolute volume therefore depends on the choice of exchange-correlation functional.
The calculated volumetric thermal expansion coefficients for PBE and PBEsol are 91 and 121~$\times$~$10^{-6}~\mathrm{K}^{-1}$, obtained from linear fits over 300-650 and 400-650~K, respectively.
The PBEsol value is close to the experimental value of about 125~$\times$~$10^{-6}~\mathrm{K}^{-1}$~\cite{Chung2012}, while PBE underestimates it by about 27\%.
For comparison, we also apply the QHA with the PBE functional using the \textsc{thermo\_pw} package~\cite{thermoPW}, which yields no free-energy minimum within the sampled volume range at any of the temperatures, as shown in Sec.~S1 of the SI~\cite{Wang2026-2}.
The phonon instability obtained with DFPT thus limits the use of the QHA to determine the equilibrium volume of cubic CsSnI$_3$.
Figure~\ref{fig:fig1}(b) shows the Helmholtz free-energy surface $F^{\mathrm{H}}(V,T)$ obtained from the seventh sTDEP iteration using PBE.
At each temperature, the equilibrium volume $V^{\mathrm{eq}}(T)$ at zero external pressure is obtained by minimizing $F^{\mathrm{H}}$ with respect to volume.
The red line traces these minima and corresponds to the seventh-iteration PBE curve in Fig.~\ref{fig:fig1}(a).
As temperature increases, the free-energy minimum shifts toward larger volumes, giving rise to positive thermal expansion.
The equilibrium volume increases approximately linearly over the temperature range shown.
These temperature-dependent equilibrium volumes are used in the subsequent calculations to account for thermal expansion.

\begin{figure*}[t]
    \centering
    \includegraphics[width=1.0\linewidth]{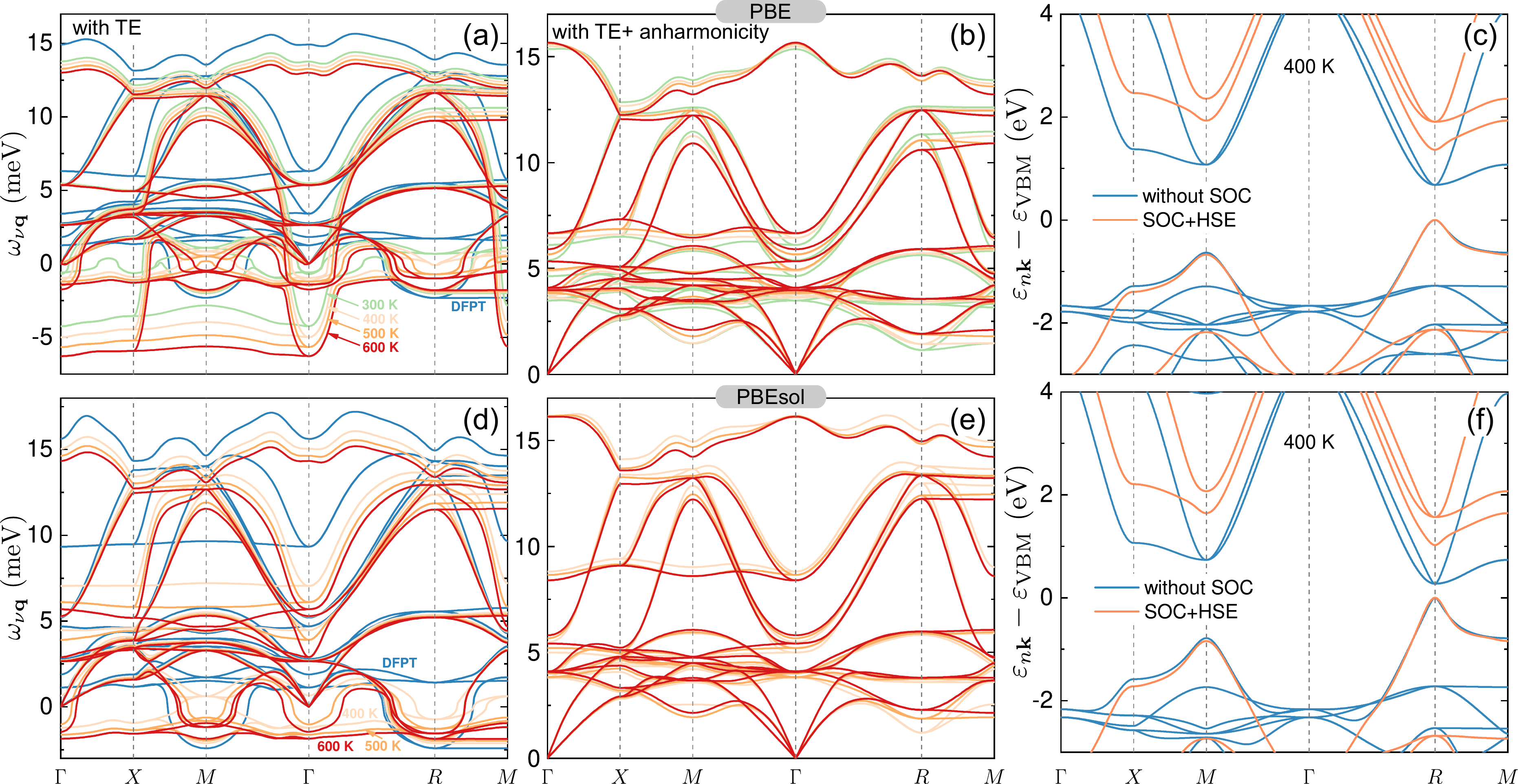}
    \caption{Phonon dispersions of CsSnI$_3$ including (a,d) the lattice thermal expansion (TE) effect, and (b,e) both TE and phonon anharmonicity, obtained with (a,b) PBE and (d,e) PBEsol.
    The harmonic DFPT dispersion at the relaxed volume is shown in blue in (a,d) for comparison.
    Electronic band structures of CsSnI$_3$ at 400~K obtained with (c) PBE and (f) PBEsol, without SOC and with SOC and HSE.
    }
    \label{fig:fig2}
\end{figure*}

Based on the temperature-dependent volumes, we further calculate the phonon dispersions and band structures shown in Fig.~\ref{fig:fig2}.
Figures~\ref{fig:fig2}(a) and~\ref{fig:fig2}(d) compare the harmonic DFPT dispersions at the relaxed volume with those calculated at the temperature-dependent volumes of Fig.~\ref{fig:fig1}, with PBE and PBEsol, respectively.
For both PBE and PBEsol, the DFPT dispersions show imaginary frequencies at $\mathbf{q}=M$ and $R$, indicating a harmonic instability.
In these results, the temperature dependence arises entirely from the change in volume.
With increasing temperature, several phonon branches soften, and imaginary modes persist throughout the temperature range shown.
The softening is particularly pronounced for PBE near $\Gamma$, where the lowest imaginary branch reaches approximately $-6$~meV at 600~K.
The corresponding instability is weaker with PBEsol, although imaginary modes remain near $\Gamma$, $M$, and $R$.
Several optical branches also shift to lower energies as the lattice expands.

To further include phonon anharmonicity, five to seven sTDEP iterations are needed for convergence, as shown in Sec.~S2 of the SI~\cite{Wang2026-2}.
With phonon anharmonicity included, as shown in Figs.~\ref{fig:fig2}(b) and~\ref{fig:fig2}(e), the imaginary frequencies along the high-symmetry path are removed for both functionals.
In addition, several low-energy branches near $M$ and $R$ harden as temperature increases.
The optical branches change comparatively little with temperature.
PBE and PBEsol show similar effects of phonon anharmonicity and yield similar temperature trends in the phonon dispersions when both thermal expansion and anharmonicity are included.

\begin{figure*}[t]
    \centering
    \includegraphics[width=1.0\linewidth]{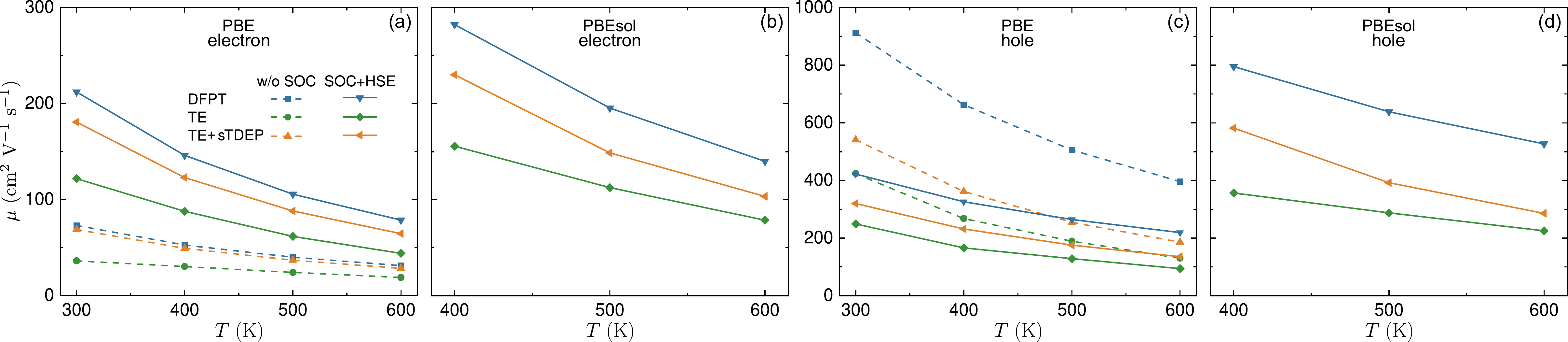}
    \caption{Temperature-dependent (a,b) electron and (c,d) hole mobilities of CsSnI$_3$ obtained with the (a,c) PBE and (b,d) PBEsol functionals.
    DFPT denotes harmonic phonons at the relaxed volume, TE denotes harmonic DFPT phonons at the thermally expanded volumes, and TE+sTDEP includes both thermal expansion and phonon anharmonicity through sTDEP.
    Dashed and solid lines are obtained without SOC and with SOC+HSE, respectively.
    For PBEsol, only SOC+HSE results are shown.
    }
    \label{fig:fig3}
\end{figure*}

\begin{figure}[t]
    \centering
    \includegraphics[width=1.0\linewidth]{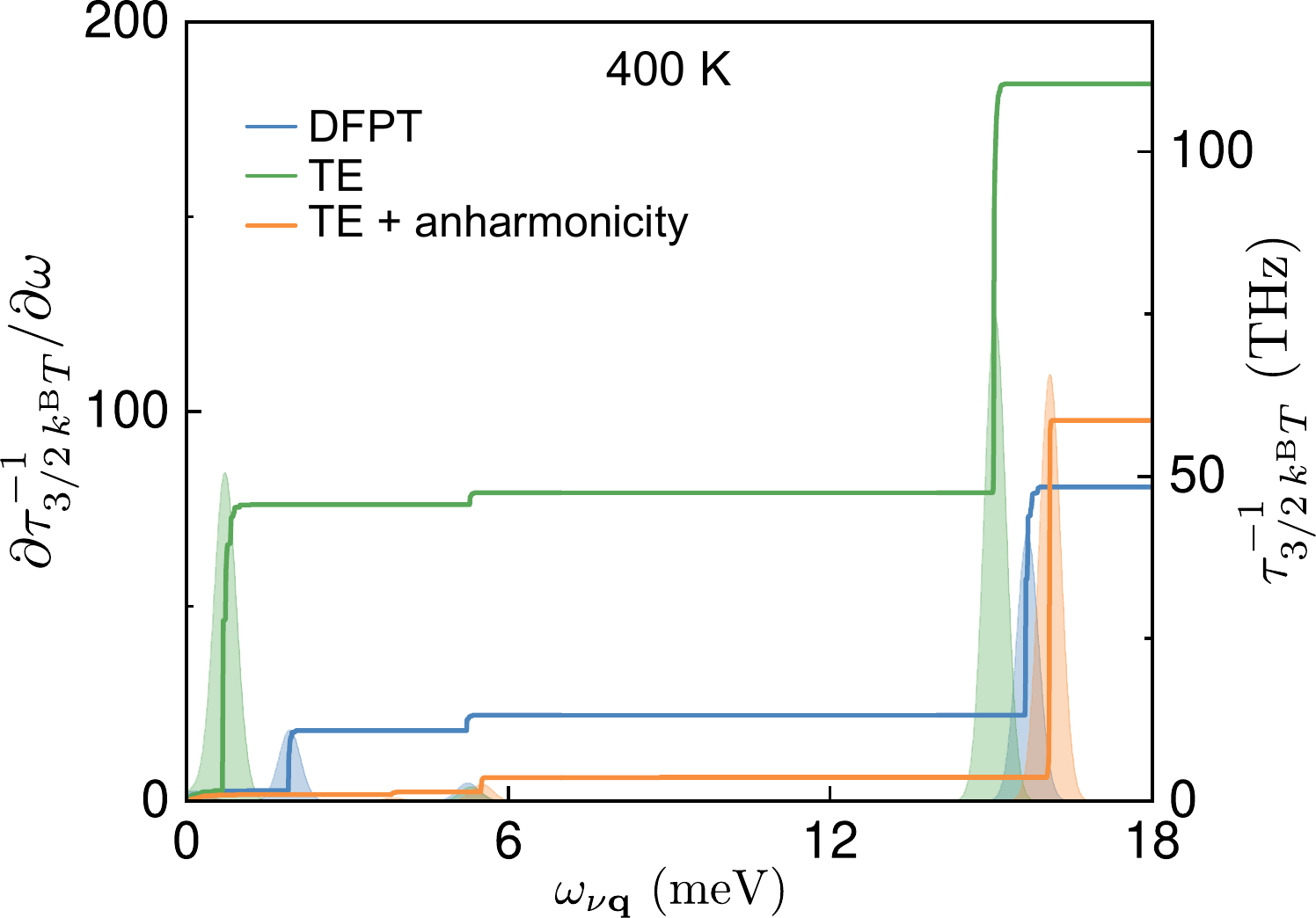}
    \caption{Spectral decomposition of the hole scattering rate in CsSnI$_3$ at 400~K, obtained with the PBEsol functional including SOC and HSE, with DFPT phonons, with thermal expansion (TE), and with both TE and phonon anharmonicity.
    The shaded peaks show the phonon-energy-resolved scattering rate (left axis) and the lines its cumulative integral (right axis), both evaluated for holes with an energy of $3k^{\mathrm{B}}T/2$ from the band edge.
    }
    \label{fig:fig4}
\end{figure}

Figures~\ref{fig:fig2}(c) and~\ref{fig:fig2}(f) show the Wannier-interpolated electronic band structures at 400~K, calculated without SOC and with HSE and SOC.
We omit the results with SOC only because the very small band gap in these calculations strongly affects the dispersion near both band edges.
These Wannier-interpolated bands agree closely with the DFT bands without SOC and with the 24-Wannier-function reference at the HSE level with SOC, as shown in Sec.~S2 of the SI~\cite{Wang2026-2}.
For both PBE and PBEsol, the shape of the band structure changes little from 300 to 600~K (Sec.~S3 of the SI~\cite{Wang2026-2}), and we therefore only compare the bands at 400~K here.
For both functionals, the band gap is direct at $R$ in the two cases shown.
On the hole side, the valence-band maximum (VBM) is formed by a single spin-degenerate band without SOC and is twofold degenerate at the HSE level with SOC.
A secondary valence-band maximum at $M$ lies below the VBM at $R$.
On the electron side, the conduction-band minimum (CBM) at $R$ is threefold degenerate without SOC.
The bands emerging from this minimum comprise two degenerate heavy-electron branches and one more dispersive light-electron branch.
At the HSE level with SOC, the conduction band at $R$ splits into a lower twofold-degenerate level, which forms the CBM, and an upper fourfold-degenerate level.

With the temperature-dependent electronic and phonon properties above, we calculate the electron and hole mobilities.
To ensure the reliability of the calculations, we compare the \textsc{EPW}-interpolated electronic bands, phonon dispersions, and electron-phonon deformation potentials with the direct DFT and DFPT results without SOC, and find good agreement in all cases (Sec.~S2 of the SI~\cite{Wang2026-2}).
With TE included, we also check that the \textsc{EPW}-interpolated electronic bands at 400~K agree closely with the Wannier-interpolated bands and with the corresponding reference bands.
The convergence of the mobilities with respect to the $\mathbf{k}$- and $\mathbf{q}$-point grids is also verified (Sec.~S2 of the SI~\cite{Wang2026-2}).

As shown in Fig.~\ref{fig:fig3}, the resulting electron and hole mobilities decrease with temperature.
Thermal expansion lowers both mobilities compared to the DFPT results at the relaxed volume.
Phonon anharmonicity partially offsets the TE-induced mobility reduction for both PBE and PBEsol.
The opposing effects of thermal expansion and phonon anharmonicity nearly cancel in Pb and Al, whereas their cancellation is incomplete in Nb~\cite{Wang2026} and in CsSnI$_3$.
In Nb, the anharmonic reduction in resistivity outweighs the TE-induced increase; in CsSnI$_3$, anharmonicity only partially offsets the TE-induced mobility reduction.
TE softens several phonon branches, resulting in more modes with low positive frequencies, which have larger thermal occupations and can enhance carrier scattering.
Including anharmonicity removes the imaginary frequencies and hardens several low-energy modes, which weakens both the phonon softening and the mobility reduction induced by TE.

\begin{table}[t]
\centering
\caption{Calculated effective masses, in units of the free-electron mass $m_0$, evaluated at $R$ along the $R-\Gamma$ and $R-M$ directions.
The subscripts le, he, e, and h denote light electrons, heavy electrons, electrons, and holes, respectively.
DFT refers to the relaxed DFT lattice and TE to the thermally expanded lattices at 400 and 500~K.
}
\label{tab:effective_mass}
\small
\setlength{\tabcolsep}{2pt}
\begin{adjustbox}{max width=\columnwidth}
\begin{tabular}{@{}cc*{7}{c}@{}}
\hline\hline
& & \multicolumn{5}{c}{PBE}
    & \multicolumn{2}{c}{PBEsol}\\
\cmidrule(lr){3-7}\cmidrule(lr){8-9}
& & \multicolumn{3}{c}{w/o SOC}
    & \multicolumn{2}{c}{SOC+HSE}
    & \multicolumn{2}{c}{SOC+HSE}\\
Lattice & Direction
& $m_{\mathrm{le}}^*$ & $m_{\mathrm{he}}^*$ & $m_{\mathrm{h}}^*$
& $m_{\mathrm{e}}^*$ & $m_{\mathrm{h}}^*$
& $m_{\mathrm{e}}^*$ & $m_{\mathrm{h}}^*$\\
\hline
\multirow{2}{*}{DFT}
& $R-\Gamma$ & 0.050 & 0.205 & 0.050 & 0.089 & 0.067 & 0.062 & 0.045\\
& $R-M$      & 0.037 & 0.751 & 0.050 & 0.089 & 0.067 & 0.062 & 0.045\\
\addlinespace[3pt]
\multirow{2}{*}{\shortstack{TE\\400~K}}
& $R-\Gamma$ & 0.074 & 0.214 & 0.075 & 0.110 & 0.087 & 0.077 & 0.057\\
& $R-M$      & 0.049 & 0.802 & 0.075 & 0.110 & 0.087 & 0.077 & 0.057\\
\addlinespace[3pt]
\multirow{2}{*}{\shortstack{TE\\500~K}}
& $R-\Gamma$ & 0.079 & 0.216 & 0.080 & 0.113 & 0.091 & 0.084 & 0.062\\
& $R-M$      & 0.051 & 0.812 & 0.080 & 0.113 & 0.091 & 0.084 & 0.062\\
\hline\hline
\end{tabular}
\end{adjustbox}
\end{table}

To assess how the changes in band structure contribute to the mobility trends, we calculate the effective masses reported in Table~\ref{tab:effective_mass} and detailed in Sec.~S3 of the SI~\cite{Wang2026-2}.
TE increases all the effective masses of Table~\ref{tab:effective_mass}, for both functionals and all the electronic-structure treatments considered.
This trend is consistent with the reduction of both electron and hole mobilities upon thermal expansion.
At the HSE level with SOC, holes are lighter than electrons, leading to a higher hole mobility with both PBE and PBEsol.
Moreover, PBEsol gives smaller effective masses and therefore higher mobilities than PBE for both carriers.
Interestingly, for PBE, including HSE and SOC increases the electron mobility and reduces the hole mobility.
The reduction in hole mobility is consistent with the larger hole effective mass.
On the electron side, the threefold degeneracy of the CBM without SOC provides additional interband scattering channels, contributing to the lower electron mobility.

To our knowledge, the drift mobility of cubic CsSnI$_3$ has not yet been measured.
Reported mobilities vary widely across samples and measurement methods, even for the same crystal phase.
For example, Zhang \textit{et al.}~\cite{Zhang2014}, Liu \textit{et al.}~\cite{Liu2022}, and Chung \textit{et al.}~\cite{Chung2012} independently reported room-temperature hole Hall mobilities of approximately 3 to 20, 54, and 585~cm$^{2}$V$^{-1}$s$^{-1}$, respectively, for black orthorhombic CsSnI$_3$, a different phase from the cubic phase studied here.
In the same study, Liu \textit{et al.}~\cite{Liu2022} also reported a hole field-effect mobility exceeding 50~cm$^{2}$V$^{-1}$s$^{-1}$ for transistors with partially Pb-substituted CsSnI$_3$ channels.

To identify the dominant phonons that limit carrier transport, we calculate the phonon-energy-resolved hole scattering rate and its cumulative integral in CsSnI$_3$ at 400~K, as shown in Fig.~\ref{fig:fig4}.
With DFPT phonons, scattering is dominated by phonons near 16~meV, with a smaller contribution near 2~meV.
Thermal expansion shifts both features to lower energies and enhances their spectral weights, increasing the total scattering rate from approximately 48 to 110~THz because of the stronger phonon softening.
Further including phonon anharmonicity strongly suppresses the low-energy contribution and shifts the dominant peak to higher energy, reducing the total rate to approximately 58~THz.
Thermal expansion and anharmonicity therefore have opposing effects on hole scattering, consistent with their impact on mobility.

\section{Conclusion}

We have investigated the combined effects of thermal expansion and phonon anharmonicity on the phonon-limited carrier mobility of cubic CsSnI$_3$.
To determine the thermal expansion, we introduced a global fit of the effective IFCs over the full volume-temperature grid within sTDEP.
By fitting force data from all sampled state points simultaneously, this approach provides a continuous representation of the volume- and temperature-dependent effective IFCs.
Together with the corresponding baseline energy, this representation enables the construction and minimization of an anharmonic Helmholtz free-energy surface, allowing thermal expansion to be determined despite the imaginary phonon modes present in the harmonic approximation.
With PBEsol, we obtain a volumetric thermal expansion coefficient of 121~$\times$~$10^{-6}~\mathrm{K}^{-1}$, compared with the experimental value of about 125~$\times$~$10^{-6}~\mathrm{K}^{-1}$.

Using the resulting temperature-dependent equilibrium volumes, we consider both thermal expansion and phonon anharmonicity in iterative Boltzmann transport calculations to assess their impact on electron and hole mobilities.
With PBEsol, SOC, and HSE, and including both thermal expansion and phonon anharmonicity, we predict phonon-limited electron and hole mobilities of approximately 230 and 582~cm$^{2}$V$^{-1}$s$^{-1}$, respectively, for the cubic structure at 400~K.
In these calculations, the perturbed potential entering the electron-phonon matrix elements is computed within the harmonic approximation, so that anharmonicity enters the mobility through the sTDEP phonon frequencies and eigenvectors.
Thermal expansion lowers both mobilities by increasing the effective masses and enhancing carrier scattering, whereas phonon anharmonicity partially offsets this reduction.
The hole scattering spectrum at 400~K shows that anharmonicity suppresses the low-energy scattering contribution enhanced by thermal expansion, while optical phonons near 16~meV dominate the remaining scattering.
Although PBE and PBEsol yield different effective masses and mobilities, both predict the same opposing effects of thermal expansion and anharmonicity.
These results highlight the importance of accounting for both thermal expansion and phonon anharmonicity when predicting carrier mobility in cubic CsSnI$_3$.

\begin{acknowledgments}

S. P. is a Research Associate of the Fonds de la Recherche Scientifique - FNRS.
This publication was supported by the Walloon Region in the strategic axe FRFS-WEL-T.
Computational resources have been provided by the Consortium des \'Equipements de Calcul Intensif (C\'ECI), funded by the FRS-FNRS under Grant No. 2.5020.11, by the Tier-1 supercomputer of the Walloon Region (Lucia) with infrastructure funded by the Walloon Region under the grant agreement No. 1910247 and by the Belgian share of the EuroHPC LUMI supercomputer.
\end{acknowledgments}

\section*{Data availability}
The data that support the findings of this article are openly available~\cite{Wang2026_3}.

\bibliography{Bibliography}

\end{document}